\documentclass[journal]{IEEEtran}

\usepackage{graphicx}
\usepackage{amsmath,bm}
\usepackage{amssymb}
\usepackage{cite}
\usepackage[export]{adjustbox}
\usepackage{comment}

\usepackage{soul,color}
\usepackage[
    colorlinks=true,
    linkcolor=blue,
    filecolor=magenta,
    urlcolor=cyan,
    citecolor=green,
]{hyperref}


\begin{document}

\title{Hardware Acceleration of Digital Memcomputing: A Scalable FPGA Approach with Double Buffering}
\author{Dyk Chung Nguyen, Yuriy V. Pershin, {\it Senior Member, IEEE}
\thanks{Dyk Chung Nguyen is with the Department of Physics and Astronomy, University of South Carolina, Columbia, SC 29208 USA (e-mail: DYKCHUNG@email.sc.edu).} 
\thanks{Yuriy V. Pershin is with the Department of Physics and Astronomy,
University of South Carolina, Columbia, SC 29208 USA (e-mail:
pershin@physics.sc.edu).}
\thanks{This work was supported by the National Science Foundation under Grant No. ECCS-2229880.}
}

\maketitle

\begin{abstract}
Digital memcomputing machines (DMMs) leverage dynamical systems to address combinatorial optimization problems, yet efficient hardware implementations remain challenging. In this work, we present a scalable FPGA-based DMM architecture for solving 3-SAT problems using a split-variable formulation, where each variable is decomposed into several components to enable efficient accumulation of updates through block RAM (BRAM). The design employs a pipelined streaming datapath operating at 200 MHz, capable of processing one clause per clock cycle. Unlike prior approaches, the architecture is problem-specific, allowing a single implementation to handle multiple instances without resynthesis. Experimental results demonstrate power-law scaling of solution time, consistent with previous DMM studies, while achieving a substantial reduction in time-to-solution compared to a reference C++ solver. Furthermore, hardware resource usage scales primarily with BRAM, enabling the solver to efficiently handle large problem instances.
\end{abstract}

\section{Introduction} \label{sec:1}

Digital memcomputing~\cite{MemComputingbook} is an unconventional computing approach~\cite{finocchio2024roadmap} in which combinatorial optimization problems are mapped onto  complex dynamical systems augmented with memory. In software, the solutions to the problems are obtained by integrating a set of ordinary differential equations (ODEs), where the fixed-point attractors of these equations represent the solutions of the problem~\cite{MemComputingbook}. The digital memcomputing machines (DMM) framework for Boolean satisfiability problems with three literals per clause (3-SAT) was introduced in \cite{Sean3SAT}, where the authors formulated a physical system governed by a particular set of ODEs. The resulting model employs a continuous representation of SAT variables supplemented by memory variables~\cite{Sean3SAT}.

Because DMMs are governed by systems of ordinary differential equations, their practical performance is strongly influenced by the numerical integration strategy. Previous DMM simulations have been executed on conventional computers or computing clusters~\cite{chung25}. The computational cost of these simulations motivates field-programmable gate array (FPGA) hardware acceleration for simulating DMM dynamics~\cite{chung23,chung24}.

FPGAs are well suited for solving DMM equations due to their combination of flexibility and high performance. FPGA acceleration has also been explored for other SAT-solving approaches~\cite{govindasamy2024accelerating,lo2025sat,amano2023efficient,yasaka2024expanding}. Govindasamy et al. accelerated Boolean constraint propagation using parallel clause processors and runtime partitioning of formulas~\cite{govindasamy2024accelerating}. SAT-Accel implements core features of modern SAT solvers, including conflict-driven clause learning, with a memory management system supporting dynamic clause storage\cite{lo2025sat}. AmoebaSATone uses an amoeba inspired parallel search algorithm, and its implementation with external DRAM extends problem size capacity beyond the on-chip memory at the cost of increased execution time~\cite{amano2023efficient,yasaka2024expanding}. These approaches illustrate different ways of organizing clause processing and memory access, which are also the main challenges in scaling DMM implementations on FPGA.

In our previous work, we explored two distinct FPGA implementations of DMMs. In the first approach~\cite{chung23}, we developed a small-scale, sequential architecture on a Nexys A7 FPGA board, where clause contributions were computed sequentially, one at a time. In the second study~\cite{chung24}, we presented a fully parallel implementation on a larger VCU118 FPGA board, in which all clauses were processed simultaneously, enabling extremely fast integration of DMM equations.

A major challenge in scaling FPGA implementations of DMMs is the efficient handling of memory accesses \cite{chung24,laforest2012multi,malazgirt2014application}. The integration of the DMM equations requires concurrent access to three variables associated with each clause, as well as the accumulation of clause contributions into shared variable states. Although these operations can be supported for small problem instances using distributed LUTRAM, the available resources are rapidly depleted, severely limiting scalability. In this work, we introduce a new FPGA-based DMM architecture that is fundamentally different from our previous implementations~\cite{chung23, chung24}. The proposed architecture combines a novel split-variable formulation with BRAM replication, double buffering, and a pipelined datapath, which allows different problem instances to be loaded without resynthesis while maintaining approximately constant computational logic requirements as the problem size increases.

\section{Memcomputing Equations for 3-SAT} \label{sec:2}
We consider the Boolean satisfiability problem (3-SAT), which asks whether there exists an assignment of $N$ Boolean variables that satisfies a conjunction (AND) of $M$ clauses. Each clause is a disjunction (OR) of three literals, where a literal corresponds to either a variable or its negation. Specifically, a clause $m$ is defined by three pairs $(p_1^m, q_1^m)$, $(p_2^m, q_2^m)$, and $(p_3^m, q_3^m)$, where $p_i^m \in \{1, \dots, N\}$ denotes the index of the variable, and $q_i^m \in \{-1, +1\}$ indicates whether the variable appears normal or negated.

In the digital memcomputing approach to 3-SAT~\cite{Sean3SAT}, the Boolean variables from a 3-SAT problem are mapped onto continuous variables $\text{v}_n \in [-1,1]$, where the Boolean value is encoded in the sign of $\text{v}_n$. 
The system’s dynamics is described in terms of three groups of variables: the primary variables $\text{v}_n$, along with two auxiliary memory variables defined for each clause—the short-term memory $x_m \in [0,1]$ and the long-term memory $y_m \in [1,10^4 M]$. 

 We follow the formulation of the evolution equations and functions presented in~\cite{chung25}:
\begin{eqnarray}
\dot{\textnormal{v}}_n&=&\sum\limits_{m=1}^My_{m}x_{m}G_{n,m}+\sum\limits_{m=1}^M\left( 1+\zeta y_{m}\right) \left(1-x_{m}\right) R_{n,m}, \;\; \nonumber \\
&& \hspace{3.8cm} n=1,\ldots,N, \label{eq:1} \\
\dot{x}_{m}&=&\beta \left( x_{m} +\epsilon \right)\left( C_m-\gamma\right),  \label{eq:2}
 \hspace{0.5cm} m=1,\ldots,M,\\
\dot{y}_{m}&=&\alpha \left( C_m-\delta\right), \label{eq:3} 
  \hspace{1.9cm}  m=1,\ldots,M. 
\end{eqnarray}
Here, $\alpha$, $\beta$, $\gamma$, $\delta$, $\epsilon$, $\zeta$ are parameters that control the evolution of the system. The clause function is defined as 
\begin{eqnarray}
    C_m&=&\frac{1}{2}\text{min}\Big[\left(1-q^m_1\textnormal{v}_{p^m_1} \right), \nonumber \\ && \left(1-q^m_2\textnormal{v}_{p^m_2} \right), \left(1-q^m_3\textnormal{v}_{p_3^m} \right)\Big],\;\;\label{eq:4}
\end{eqnarray}
such that the clause $m$ is satisfied when $C_m < \frac{1}{2}$.
The functions $G_{n,m}$ and $R_{n,m}$ define the contribution of clause $m$ to the evolution of the primary variable $\text{v}_n$ according to 
\begin{eqnarray}
    G_{n,m}&=&\begin{cases}
 0, \hspace{7mm} n\notin \{p^m_1,p^m_2,p^m_3\},\\
 \frac{1}{2} q^m_i\text{min}\Big[\left( 1-q^m_j\textnormal{v}_{p^m_j}\right),  \left( 1-q^m_k\textnormal{v}_{p^m_k}\right)\Big] \mid \\ \hspace{1cm} \mid \{ p^m_i=n, j\neq k\neq i\}, \hspace{1mm} \text{otherwise}, \label{eq:5}
\end{cases}
\\
R_{n,m}&=&\begin{cases}
    q^m_iC_m
    \hspace{0.1cm} \text{if } C_m=\frac{1}{2}\left(1-q^m_i\textnormal{v}_{p^m_i} \right)\mid \{ p^m_i=n\} \\
    0, \hspace{1mm} \text{otherwise}. \label{eq:6}
  \end{cases}
\end{eqnarray}

In general, the first sum in Eq.~(\ref{eq:1}) acts as a gradient-like term that drives the system toward a satisfactory configuration, while the second sum introduces rigidity that stabilizes clauses once they are satisfied.
The short-term memory variables $x_m$ track unsatisfied clauses and select between gradient-like and stabilizing dynamics, while long-term memory variables $y_m$ track unsatisfied clauses and promote their resolution, effectively acting as adaptive weights. 

The parameters $\alpha$ and $\beta$ control the rate of evolution of the long- and short-term memory variables $y_m$ and $x_m$ respectively. Parameters $\delta$ and $\gamma$ define the clause-satisfaction thresholds that determine whether the corresponding memory variables increase or decrease during the evolution. In particular, the larger values of the clause function $C_m$ affect the memory variables stronger, causing persistently unsatisfied clauses to receive increased weight in the dynamics. $\epsilon$ is a small offset that prevents the short-term memory update $\dot{x}_m$ from becoming inactive when $x_m$ is too small. $\zeta$ determines how strongly the long-term memory variable $y_m$ affects the rigidity term (the second sum in Eq.~(\ref{eq:1})).

In this work, Eqs.~(\ref{eq:1})–(\ref{eq:3}), supplemented by Eqs.~(\ref{eq:4})-(\ref{eq:6}), are numerically integrated using the forward Euler scheme. In particular, Eq.~(\ref{eq:1}) is discretized  as $\text{v}_n(t+\Delta t) = \text{v}_n(t) + \dot{\text{v}}_n(t)\Delta t$, where $\dot{\text{v}}_n(t)$ denotes the right-hand side of Eq.~(\ref{eq:1}). The adoption of the forward Euler method enables an efficient implementation of DMMs on FPGA architectures. 

\section{Split-Variable Architecture} \label{sec:3}

We note that the summation in Eq.~(\ref{eq:1}) includes contributions from all clauses involving the variable $\text{v}_n$. In our prior work, a fully parallel FPGA implementation~\cite{chung24} evaluated these contributions simultaneously, enabling extremely fast integration but at the expense of logic resources that scaled linearly with problem size. In that implementation, distributed LUTRAM was used to support the required memory access patterns. However, each clause evaluation requires concurrent access to multiple variables, leading to multiple read and write operations, and the limited capacity of LUTRAM constrains scalability. As a result, fully parallel designs are strongly limited by available logic and memory resources.
Furthermore, the most optimal realizations are instance-specific and therefore require resynthesis for each new problem instance.

As a possible solution, block RAM (BRAM) can be used to store system variables and support larger problem instances. However, BRAM imposes access constraints due to its limited dual-port interface, preventing simultaneous access to and update of all variables associated with a clause within a single clock cycle. Consequently, the DMM equations used in the FPGA implementation must be adapted to accommodate restricted memory bandwidth and enable sequential access patterns.

\begin{figure*}[t]
    \centering
    \includegraphics[width=0.85\linewidth]{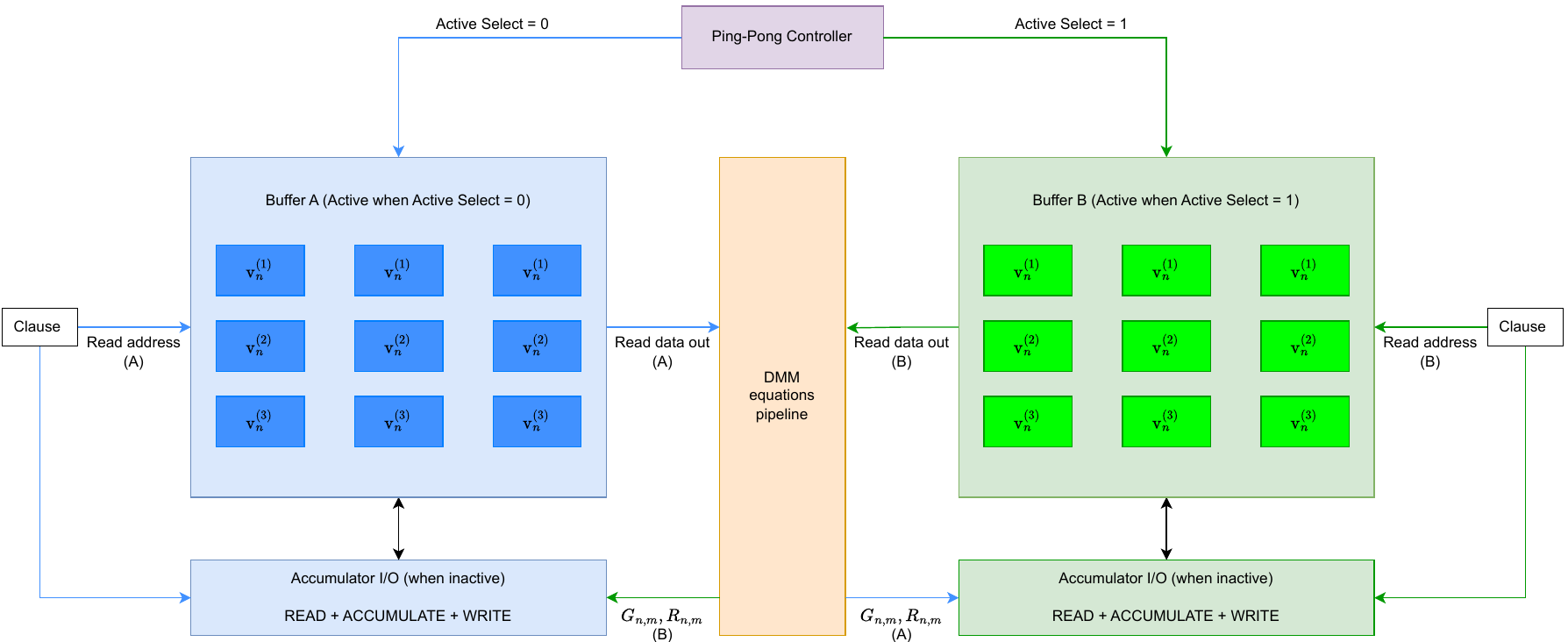}
    \caption{
    BRAM double-buffering (ping-pong) scheme for the split-variable update. Each buffer contains three copies of each subvariable group. One buffer supplies the current states while the other accumulates updates. The buffer roles are exchanged after each step.}
    \label{fig:brams}
\end{figure*}

To address the memory access bottleneck, we exploit the structure of Eq.~(\ref{eq:1}). The coefficients $G_{n,m}$ and $R_{n,m}$ define sparse clause--variable contribution matrices, denoted by $\hat{G}$ and $\hat{R}$. In general, each column of $\hat{G}$ contains three nonzero entries, while each column of $\hat{R}$ contains a single nonzero entry. Moreover, the specific expressions of these nonzero elements are determined by the relative magnitudes of the three literals within each clause.

The literals associated with clause $m$ are defined as
\begin{equation}
l_k^{m} = q_k^{m} \, \text{v}_{p^m_{k}}, \quad k = 1,2,3.
\label{eq:7}
\end{equation}
At each integration step, the FPGA compares the values of the three literals in clause $m$ and reorders them from largest to smallest. Each literal retains its index and sign under this permutation. The resulting order satisfies
\begin{equation}
l^m_{(1)} \geq l^m_{(2)} \geq l^m_{(3)}, \label{eq:8}
\end{equation}
where $l^m_{(k)} = q^m_{(k)} \, \text{v}_{p^m_{(k)}}$. Here, the parentheses indicate the ordered literals; $p^m_{(k)}$ denotes the index of the variable corresponding to the $k$-th ordered literal in clause $m$, and $q^m_{(k)}$ its associated sign. This ordering enables Eqs.~(\ref{eq:4})--(\ref{eq:6}) to be rewritten according to the position of the literal containing the variable $\text{v}_n$:
\begin{equation}
    C_m = \frac{1}{2}(1-l^m_{(1)}), \label{eq:9}
\end{equation}
\begin{eqnarray}
    G_{n,m}^{(1)}&=&\begin{cases}
 \frac{1}{2} q_{(1)}^m (1-l_{(2)}^m) \hspace{0.5cm} \textnormal{if} \hspace{0.5cm} n = p_{(1)}^m, \\ \label{eq:10}
 0, \hspace{2.3cm} \text{otherwise},
\end{cases}
\end{eqnarray}
\begin{eqnarray}
    G_{n,m}^{(2)}&=&\begin{cases}
 \frac{1}{2} q_{(2)}^m (1-l_{(1)}^m)\hspace{0.5cm} \textnormal{if} \hspace{0.5cm} n = p_{(2)}^m, \\ \label{eq:11}
 0, \hspace{2.3cm} \text{otherwise},
\end{cases}
\end{eqnarray}
\begin{eqnarray}
    G_{n,m}^{(3)}&=&\begin{cases}
 \frac{1}{2} q_{(3)}^m (1-l_{(1)}^m)\hspace{0.5cm} \textnormal{if} \hspace{0.5cm} n = p_{(3)}^m,\\ \label{eq:12}
  0, \hspace{2.3cm} \text{otherwise},
\end{cases}
\end{eqnarray}
and
\begin{eqnarray}
    R_{n,m}&=&\begin{cases}
 q_{(1)}^m C_m\hspace{0.5cm} \textnormal{if} \hspace{0.5cm} n = p_{(1)}^m ,\\ \label{eq:13}
 0, \hspace{1.9cm} \text{otherwise}.
\end{cases}
\end{eqnarray}

Then, Eq.~(\ref{eq:1}) is decomposed into three equations involving the subvariables, as follows:
\begin{equation}
    \dot{\text{v}}_n^{(1)} = \sum_m^M y_m x_m G_{n,m}^{(1)} + \sum_m^M (1+\zeta y_m)(1-x_m) R_{n,m}, \label{eq:15}
\end{equation}
\begin{equation}
    \dot{\text{v}}_n^{(2)} = \sum_m^M y_m x_m G_{n,m}^{(2)}, \label{eq:16}
\end{equation}
\begin{equation}
    \dot{\text{v}}_n^{(3)} = \sum_m^M y_m x_m G_{n,m}^{(3)}. \label{eq:17}
\end{equation}
In our scheme, Eqs.~(\ref{eq:15})-(\ref{eq:17}) are integrated independently and the primary variables are reconstructed according to
\begin{equation}
    \text{v}_{n} = \text{v}^{(1)}_{n} + \text{v}^{(2)}_{n} + \text{v}^{(3)}_{n}. \label{eq:19}
\end{equation}

A possible extension of the split-variable architecture to $k$-SAT is discussed in the supplementary material.

\section{FPGA Implementation} \label{sec:4}

\subsection{Overall Datapath and Execution Flow}

We implemented the design on a Xilinx VCU118 FPGA board based on the Virtex UltraScale+ architecture, featuring 1.18M LUTs, 6840 DSPs, and 2160 BRAM36 blocks. All DMM computations are executed on the FPGA, while an on-chip MicroBlaze soft processor handles data initialization, configuration, and control. We note that the MicroBlaze processor does not participate in DMM computations once the solver is started. The reported walltimes correspond only to the execution times of DMM. All the clause data transfer and register configuration times are excluded.
All variables and intermediate values use the Q16.48 format, with 16 integer bits and 48 fractional bits.

The DMM core processes one clause every clock cycle through a streaming pipeline each integration step until the satisfying assignment is found ($C_m < 0.5$ for all $m$) or the maximum number of $10^6$ integration steps is reached. For each clause, the datapath reads three variable indices and their corresponding signs first. We then retrieve nine split variables which are then summed to reconstruct three variables needed for the clause evaluation. The pipeline then evaluates the clause function, $G$ and $R$ terms, $\dot{x}_m$ and $\dot{y}_m$ within fourteen cycles. Once the pipeline is filled, the datapath computes a new clause every clock cycle.

The resulting clause contributions are accumulated and then used in the forward Euler update of the split-variable dynamics. The procedure is repeated for all clauses in the instance, so that one complete pass through all clauses corresponds to one integration step.

\subsection{Memory Organization}

The variables are stored in BRAM using a multi-bank architecture. As described in Sec.~\ref{sec:3}, each variable is divided into three subvariables, each subvariable assigned to a separate memory bank. This organization enables independent accumulation and updating of variables with different roles within a clause while preventing write conflicts. 
In Fig.~\ref{fig:brams} buffers A and B contain nine BRAM banks. Due to the limited number of BRAM access ports, each buffer stores three copies of each subvariable, so that the three variable indices of each clause could be read simultaneously.
All variable updates are replicated across these duplicate BRAM blocks as well.  The auxiliary memory variables and clause data that contains variable indices and signs are stored in separate BRAM blocks indexed by $m$. Since the design pipeline processes one clause per clock cycle, these memories are accessed sequentially and do not require any replication.

In addition, a double-buffering (ping-pong) scheme~\cite{zhao2019performance}, shown in Fig.~\ref{fig:brams}, is employed. Under this scheme, one set of memory banks is used to read the current variable states, while the other set accumulates and stores the updated values. After each integration step, the roles of the two sets are exchanged. This separation ensures that all clauses are evaluated using the same variable state at time \(t\), while the contributions for the next integration step are accumulated in the other buffer.

We note that the accumulation stage may introduce pipeline stalling when the same variable appears in multiple consecutive clauses. To maintain one clause per cycle throughput, the input instances are preprocessed with a script that shuffles all clauses in a way so that the same variable does not appear in more than two consecutive clauses. The implemented logic can handle two consecutive clauses without stalling the pipeline. All instances used in this work satisfied this preprocessing constraint. Instances for which this ordering cannot be obtained are outside the scope of the current implementation.

The complete hardware design--including the RTL, software interface, and preprocessing scripts--is available in an open-source repository~\cite{github_link_DMM}.

\section{Results} \label{sec:5}

\begin{figure}
    \centering
    (a) \includegraphics[width=0.75\columnwidth]{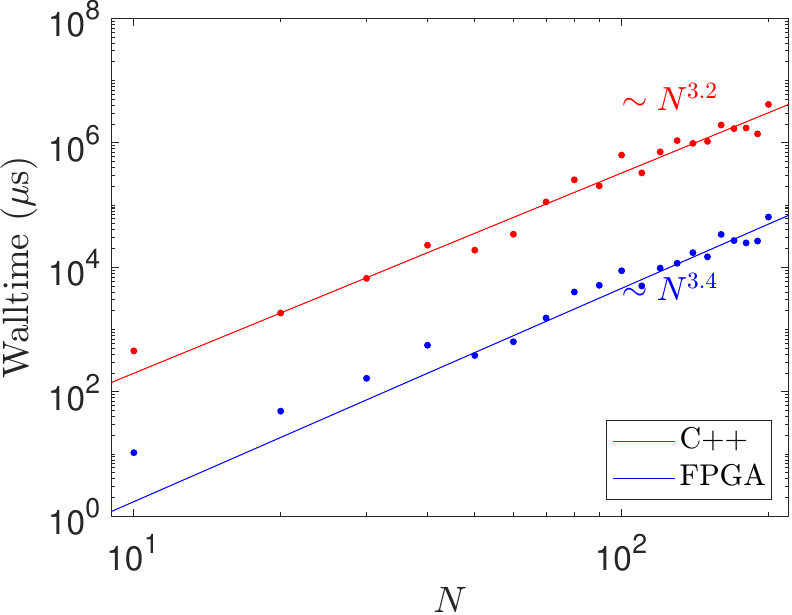} \\
    (b) \includegraphics[width=0.75\columnwidth] {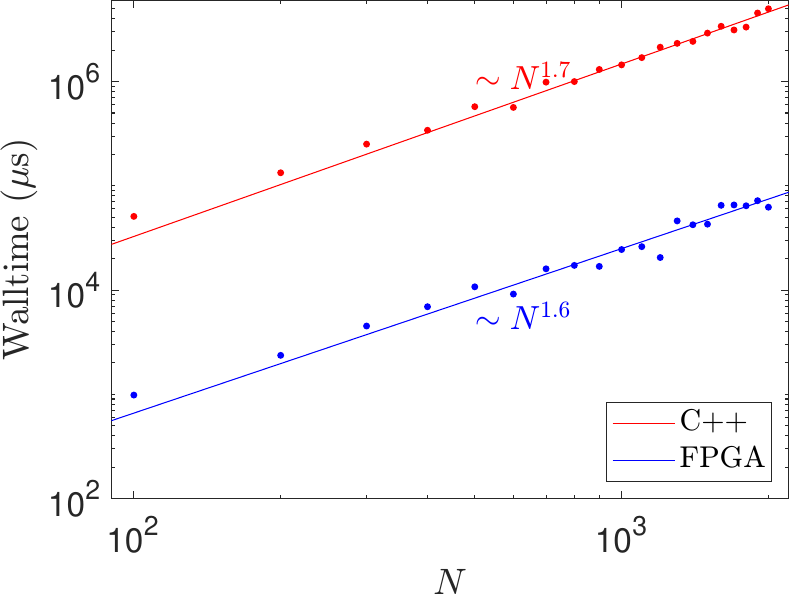} 
    \caption{Median time to solution as a function of problem size $N$ for Barthel 3-SAT instances~\cite{barthel2002hiding} with clause-to-variable ratio $M/N=4.3$ (a) and 7 (b). These results were obtained using the same set of instances for both the FPGA implementation and the C++ solver. Each point represents the median over 50 instances.}
    \label{fig:n_vs_walltime_2}
\end{figure}

\begin{table*}[t]
    \centering
    \caption{Resource utilization and scalability comparison of this work, the C++ solver, and earlier FPGA implementations of DMMs. Walltimes and FPGA resource counts are reported as median values over five instances with $N = 100$, $M/N = 4.3$.}
    \begin{tabular}{lcccccccc}
         Work & Scaling exponent & Walltime (ms) & LUT & FF & DSP & BRAM & Max $N$ & Clock frequency\\ 
         \hline
    This work FPGA & $\sim N^{3.4}$ & 3.9 & 8743 & 6065 & 83 & 136 & $\approx 27000$ & 200 MHz \\
    C++ solver & $\sim N^{3.2}$ & 637 & -- & -- & -- & -- & -- & -- \\
    Sequential FPGA~\cite{chung23} & $\sim N^{2.8}$ & 662 & 60205 & 5382 & 10 & 3 & $\approx 7500$ & 100 MHz \\
    Fully parallel FPGA~\cite{chung24} & $\sim N^{2.3}$ & 0.2 & 754658 & 65115 & 4300 & 0  & $\approx 150$ &  10 MHz\\    
    \end{tabular}
    
    \label{tab:walltime comparison}
\end{table*}

For a practical evaluation, we considered random satisfiable 3-SAT instances generated using the method of Barthel et al.~\cite{barthel2002hiding}. We considered two clause-to-variable ratios, $M/N = 4.3$ and $M/N = 7$. The former is known to produce particularly challenging instances, whereas instances at $M/N = 7$ are substantially easier to solve. The initial values of all variables across all instances were fixed. Specifically, we used $y_{m}(t = 0)=1$, $x_{m}(t = 0)=0.5$, $\text{v}_n^{(1)} = \text{v}_n^{(2)} = \text{v}_n^{(3)} = 0$
The parameters in Eqs.~(\ref{eq:1})-(\ref{eq:3}) were adopted from Ref.~\cite{Sean3SAT} as follows: $\alpha = 5$, $\beta = 20$, $\delta = 0.05$, $\gamma = 0.25$, $\epsilon = 10^{-3}$, $\zeta = 0.1$ (for $M/N=7$), and $\zeta = 0.001$ (for $M/N=4.3$). The integration time step was fixed at $\Delta t=2^{-4}$ for all instances and benchmark cases.

\subsection{Walltime scaling}

This new design, implemented on the VCU118 FPGA board, enabled operation at a 5 ns clock period corresponding to a clock frequency of 200 MHz. As noted earlier, once the pipeline is fully populated, the system processes one clause per clock cycle. Consequently, the total execution time scales as

\begin{equation}
    T_{total} = S (M + 14) T_{clk},
\end{equation}
where $S$ is the number of integration steps and $T_{clk}$ is the clock period, which is 5 ns for a 200 MHz clock, and the additional 14 cycles correspond to the time it takes to fill the pipeline, after which the solver processes one clause per cycle. Thus, each integration step scales linearly with the number of clauses. A pipeline timing illustration is provided in the supplementary material.

Figure~\ref{fig:n_vs_walltime_2} shows the time to solution as a function of the size of the problem for the clause-to-variable ratios $M/N = 4.3$ and $7$. Both solvers successfully solved all 50 instances at each data point, for which the median walltime is reported.
We observe approximate power-law scaling of $\sim N^{3.22 \pm 0.61}$ and $\sim N^{1.66 \pm 0.09}$ for the C++ solver, and $\sim N^{3.43 \pm 0.55}$ and $\sim N^{1.58 \pm 0.16}$ for the FPGA implementation, for $M/N = 4.3$ and $7$, respectively. The quoted uncertainties represent the standard deviations of the fitted scaling exponents. Despite similar asymptotic scaling, the FPGA implementation achieves significantly lower wall-clock time than the C++ solver.

Additional results for SATLIB~\cite{hoos2000satlib} instances with controlled backbone sizes, containing 100 variables and 403 clauses, as well as the BRAM utilization as a function of $N$, power consumption, energy-to-solution, and utilization comparison with other hardware implementations are provided in the supplementary material.

\section{Discussion} \label{sec:6}

We summarize the main architectural and performance differences in Table~\ref{tab:walltime comparison} while also comparing it with previous FPGA implementations of DMM as well as the reference C++ solver. The algorithmic performance of DMMs relative to other solution methods has previously been investigated for planted-solution 3-SAT instances~\cite{Sean3SAT} and three-regular three-XORSAT instances~\cite{kowalsky20223}. In the present work, we use a C++ implementation of the DMM equations as a reference to evaluate the acceleration achieved by the proposed FPGA architecture. The comparison shows that the present design is not intended to outperform the fully parallel implementation for the small problem sizes, but instead rather to remove the resynthesis and resource bottlenecks that prevented the previous FPGA designs from scaling to solve larger instances. 

The fully parallel implementation computes all clauses at the same time, and because of this, it solves the instances the fastest. However, the speed comes at a very high hardware cost, since the required logic grows with both the number of variables $N$ and clauses $M$. 
This is shown in Table~\ref{tab:walltime comparison} as the present design is slower than the fully parallel at $N=100$, but uses way fewer LUTs, flip-flops, and DSP blocks.

However, these advantages are accompanied by several tradeoffs. In contrast to the fully parallel implementation~\cite{chung24}, where all clauses were processed concurrently, the present design requires significantly more cycles for each integration step. Furthermore, the split-variable formulation described in Sec.~\ref{sec:3} introduces extra degrees of freedom because each variable is decomposed into several components. Consequently, clamping to $[-1,1]$ is performed only after the summation stage, resulting in altered dynamics. We discuss the split-variable formulation and clamping in more detail in supplementary material.

\section{Conclusion} \label{sec:7}

In this work, we presented a scalable pipelined FPGA implementation of digital memcomputing machines to solve 3-SAT problems based on a new split-variable architecture. We reformulated the DMM equations to enable independent accumulation of clause contributions, which allowed for an efficient hardware realization.

The architecture achieves 200 MHz on the Xilinx VCU118 FPGA board while processing one clause per clock cycle. Unlike previous FPGA implementations, this approach eliminates the need for instance-specific resynthesis. 
FPGA and C++ solvers exhibited a similar power-law scaling of the time to solution. As the problem size increased, only BRAM usage grew linearly, while the amount of LUT, FF, DSP used remained approximately constant.

Future work will investigate the use of external memory, such as DDR4 or HBM, to extend the solver beyond the current BRAM-limited problem size. This will require the development of a more advanced memory hierarchy and incorporation of buffering or caching strategies to mitigate external-memory latency while preserving as much of the current pipeline throughput as possible.

\section*{Acknowledgement}

The authors express their gratitude to Yuan-Hang Zhang and Massimiliano Di Ventra for many interesting discussions. 

The authors gratefully acknowledge the computational resources provided by the Hyperion high performance computing cluster at the University of South Carolina. We also acknowledge the technical assistance and resources provided by Research Computing at the University of South Carolina (RRID:SCR\_027488).



\end{document}